\pdfoutput=1
\documentclass[10pt,conference]{IEEEtran}
\IEEEoverridecommandlockouts

\usepackage{cite}
\usepackage{amsmath,amssymb}
\usepackage{amsthm}
\usepackage{algorithm}
\usepackage{algorithmic}
\usepackage{booktabs}
\usepackage{graphicx}
\usepackage{textcomp}
\usepackage{xcolor}
\usepackage{listings}
\usepackage{tikz}
\usepackage{framed}
\let\oldframed\framed
\let\endoldframed\endframed
\renewenvironment{framed}
  {\edef\savedparindent{\the\parindent}\oldframed\noindent\minipage{\linewidth}\setlength{\parindent}{\savedparindent}}
  {\endminipage\endoldframed}
\usepackage[hidelinks]{hyperref}
\usetikzlibrary{arrows.meta,positioning,shapes.geometric,fit,calc,backgrounds}

\newcommand{\tool}{OpCraft}
\newcommand{\csa}{Clang Static Analyzer}
\newcommand{\code}[1]{\texttt{#1}}
\newcommand{\irfull}{Summary Repair IR}
\newcommand{\ir}{SRI}

\newtheoremstyle{defstyle}{6pt}{6pt}{\normalfont}{}{\bfseries}{.}{0.5em}{\thmname{#1}\thmnumber{ #2}\thmnote{ (#3)}}
\theoremstyle{defstyle}
\newtheorem{definition}{Definition}

\newcommand{\op}[1]{\textsc{#1}}

\newcommand{\fn}[1]{\texttt{#1}}

\newcommand{\stdchecker}{the CSA standard-library summary implementation}
\newcommand{\stdcheckerfile}{the CSA standard-library summary implementation}
\newcommand{\clangeval}{\texttt{clang\_analyzer\_eval}}

\lstdefinestyle{CExample}{
  basicstyle=\ttfamily\scriptsize,
  keywordstyle=\bfseries\color{blue!45!black},
  commentstyle=\itshape\color{gray!65!black},
  stringstyle=\color{teal!45!black},
  numbers=none,
  breaklines=true,
  breakatwhitespace=true,
  columns=fullflexible,
  keepspaces=true,
  showstringspaces=false,
  frame=single,
  framerule=0.3pt,
  framesep=3pt,
  rulecolor=\color{black!25},
  backgroundcolor=\color{black!2},
  xleftmargin=1pt,
  xrightmargin=1pt,
  aboveskip=4pt,
  belowskip=4pt,
  tabsize=2
}

\lstdefinelanguage{YAML}{
  keywords={true,false,null,operator,bind,params,function,site,param,condition,case,errno_value},
  keywordstyle=\color{blue!60!black}\bfseries,
  sensitive=false,
  comment=[l]{\#},
  morestring=[b]',
  morestring=[b]"
}

\lstdefinelanguage{PatchDiff}{
  keywords={ArgConstraint,Case,NotNull,IsNull,IsNonNull,RetEquals,NonZero,ArgNo,Ret,NotNullBuffer,BufferSize,ComparisonConstraint,ReturnValueCondition,ErrnoNEZeroIrrelevant,ErrnoMustNotBeChecked},
  keywordstyle=\color{blue!55!black}\bfseries,
  morecomment=[l][\color{red!65!black}]-,
  morecomment=[l][\color{green!45!black}]+,
  morecomment=[l][\color{blue!60!black}\bfseries]{@@},
  morecomment=[l][\itshape\color{gray!65!black}]{//}
}

\lstdefinestyle{PatchDiffStyle}{
  language=PatchDiff,
  basicstyle=\ttfamily\scriptsize,
  numbers=none,
  breaklines=true,
  breakatwhitespace=true,
  columns=fullflexible,
  keepspaces=true,
  showstringspaces=false,
  frame=single,
  framerule=0.3pt,
  framesep=4pt,
  rulecolor=\color{black!25},
  backgroundcolor=\color{black!1},
  xleftmargin=0pt,
  xrightmargin=0pt,
  aboveskip=4pt,
  belowskip=4pt,
  captionpos=b,
  abovecaptionskip=4pt,
  belowcaptionskip=2pt
}

\begin{document}

\title{Separate What from How: Repairing Static Analyzer Summaries with a Typed Repair IR}

\author{
\IEEEauthorblockN{Jinbao Chen, Zixiang Zhou, Yu Zhang\IEEEauthorrefmark{1}\thanks{\IEEEauthorrefmark{1}Corresponding author.}}
\IEEEauthorblockA{University of Science and Technology of China\\
zkd18cjb@mail.ustc.edu.cn, zkd25zzx@mail.ustc.edu.cn, yuzhang@ustc.edu.cn}
}

\maketitle

\begin{abstract}
Static analyzers rely on API summaries to model library calls. Flawed summaries can cause false alarms or hide real bugs. Repairing them requires preserving dependencies among summary facts, which free-form LLM edits can violate. We present OpCraft, a system that uses counterexamples to validate repairs to static-analyzer API summaries. OpCraft expresses LLM-selected edits in Summary Repair IR (SRI), a typed intermediate representation that makes operator applicability, effects, dependencies, bindings, and ordering explicit. Deterministic backends translate SRI sequences into validation code and analyzer patches. OpCraft accepts a repair only when the generated code produces the expected analyzer behavior. We evaluate OpCraft on single-defect and multi-defect benchmarks for the Clang Static Analyzer (CSA). Across three LLMs, OpCraft repairs at least 96\% of single-defect tasks at pass@1, compared with 30\% to 37\% for free-form repair. It also remains effective on multi-defect tasks. Ablations show that reliable repair requires typed applicability, effects, and dependency semantics beyond output schema checks. CSA C++ patch candidates generated from accepted SRI sequences pass both per-task LLVM validation and the full CSA regression suite.

\end{abstract}


\section{Introduction}
\label{sec:introduction}

Static analyzers automatically detect potential bugs in source code without executing it, making them widely used in continuous integration and code review~\cite{ayewah2008using,bessey2010few,sadowski2018lessons}.
To reason about library calls whose implementations are unavailable or too costly to analyze directly, many analyzers rely on summary models: path-sensitive analyzers such as \csa{} (CSA) and Infer use API summaries, CodeQL uses reusable library and data-flow models, and Cppcheck uses library configuration facts~\cite{clangsa,calcagno2015infer,codeqlmodels,cppcheckmanual}.
These summaries compactly describe how a call affects parameters, return values, global state, and resources, encoding facts such as ``this argument must be non-null'' or ``failure returns \code{-1} and sets \code{errno}'' inside checker implementations.
For example, overly restrictive models of standard memory allocation APIs may produce false positives on safe code, while missing error-handling paths for resource acquisition APIs may hide critical bugs and produce false negatives~\cite{llvm135720, llvm78079}.
Consequently, these summaries represent a significant manual maintenance burden. Developers must handcraft and continually update thousands of lines of specification code and regression tests to keep pace with evolving libraries. In CSA, for example, standard-library summaries alone span more than 3,000 lines of C++ definitions and are validated by an extensive regression test suite~\cite{llvmstdchecker,clangsa}.

To alleviate this manual burden, prior research has extensively explored automated summary generation, inferring API specifications from source code, documentation, or execution traces~\cite{acharya2009mining,kang2016apex,defreez2019eesi,chibotaru2019taint,dainfer2024,chapman2025eesillm,doc2spec2009,ernst2001daikon}.
However, maintaining mature analyzers often requires repairing existing summaries rather than regenerating them from scratch.
A full replacement may discard correct facts accumulated through years of development and testing, while also introducing new inconsistencies.
Recent LLM-based work targets static-analysis objects such as Semgrep rules~\cite{rulerefiner2025}, synthesized checkers~\cite{knighter2025}, CodeQL specifications~\cite{iris2025}, and static analysis alerts~\cite{xiao2026predicatefix}.
These systems refine rules, synthesize checkers, infer specifications, or repair individual alerts, but they do not directly repair the semantic summary models used by path-sensitive analyzers to reason about library behavior.

A natural alternative is to ask an LLM to edit the summary implementation directly.
However, summary repair is not ordinary code generation.
A correct patch must preserve consistency among interacting facts in a typed summary representation, often while choosing among several plausible edits for the same observed failure.
Without repair-specific constraints, free-form LLM edits may produce syntactically valid changes that omit required facts, leave contradictory clauses, or apply the wrong semantic action.

In real analyzer maintenance, developers do not repair summaries in a vacuum. They typically start from a mostly correct summary and a concrete counterexample, such as a false positive or false negative, that points to an affected API and suggests a likely summary-defect family.
This context turns the task from open-ended code generation into a targeted repair problem: the system must choose the correct semantic edit, encode it in the analyzer's summary language, and validate the fix against both the counterexample and existing regressions.
Similar to Automated Program Repair (APR), where fault localization narrows the repair context~\cite{legoues2012genprog,mechtaev2016angelix}, the central challenge is to produce a valid summary repair within this constrained context.
To our knowledge, no existing system achieves such counterexample-validated, regression-preserving repair for mature analyzer summaries.

To bridge this gap, we present \tool{}, a repair system for API-summary maintenance.
The key design principle is to separate \emph{what} to repair from \emph{how} to realize the repair: the LLM selects semantic repairs as a typed \ir{} sequence over summary atoms, while deterministic backends translate it into C model functions for validation and then CSA C++ patches.

This design follows from three structural properties of summary repair.
First, summary facts interact with one another and require dependency-aware representation.
Second, typed summary languages require precise code generation rather than free-form edits.
Third, the same observed failure may admit multiple plausible repair operators, so each operator must make its applicability, effects, and semantic polarity explicit.
Accordingly, \tool{} builds a dependency graph over typed semantic facts, maps repair decisions to \ir{}, generates C model functions for fast validation, and accepts repairs only when validation confirms the expected analyzer behavior.
For validated repairs, \tool{} emits CSA C++ patches.

Together, these choices turn summary repair into a constrained, checkable repair workflow. This paper makes the following contributions:

\begin{itemize}
    \item We formulate counterexample-validated API-summary repair as a constrained repair problem over typed semantic facts. We construct a benchmark from real historical LLVM/CSA summary changes and controlled reverse mutations of CSA summary templates, covering single-defect tasks and multi-defect stress tests.

    \item We introduce \tool{}, an LLM-assisted repair system that separates semantic repair selection from code generation.
    \tool{} uses \irfull{} (\ir{}), a typed intermediate representation for API-summary repair that represents repairs as ordered operator statements over summary atoms.
    A deterministic code generator then translates accepted \ir{} repairs into C model functions for fast validation and, after validation, CSA C++ patches.

    \item We evaluate \tool{} against free-form code repair and progressively constrained baselines. Across three LLMs, \tool{} succeeds on at least 96\% of single-defect repair tasks at pass@1, versus 30\%--37\% for free-form repair, a $2.6$--$3.3\times$ higher repair success rate. We also show that the generated CSA C++ patches pass both task-specific validation and the full LLVM/CSA regression suite.
\end{itemize}

The remainder of the paper is organized as follows:
Section~\ref{sec:background} introduces API summaries and motivating examples.
Section~\ref{sec:method} presents \tool{}'s full workflow.
Section~\ref{sec:evaluation} reports the evaluation.
Sections~\ref{sec:related}--\ref{sec:conclusion} discuss related work, threats to validity and scope, and conclude.

\section{Background and Motivating Examples}
\label{sec:background}

\subsection{API Summaries in Static Analyzers}

Static analyzers use summaries to represent library calls whose implementations are unavailable or too costly to analyze directly.
At a call site, a summary acts as a compact substitute for the library implementation: it constrains arguments, splits execution into return cases, and updates abstract state such as \code{errno}, aliases, or resources.
Summary accuracy therefore directly affects both precision and recall.
For example, Infer uses procedure summaries, CodeQL packages reusable library and data-flow models, and Cppcheck exposes library summary configurations~\cite{calcagno2015infer,codeqlmodels,cppcheckmanual}.
In CSA, a widely used path-sensitive analyzer based on symbolic execution, checker summaries model standard-library functions~\cite{clangsa,cadar2013symbolic}.
For example, in \stdcheckerfile, summaries encode API behavior through \emph{Cases}, which describe path-specific return and errno behavior, and \emph{ArgConstraints}, which encode preconditions like non-nullness~\cite{llvmstdchecker}.

Summary layers are maintenance-heavy: in CSA, standard-library summaries occupy over 3,000 lines of C++ definitions whose correctness is validated against an extensive suite of regression tests~\cite{llvmstdchecker,clangsa}.
A single API may require interacting facts: argument nullness, return-value ranges, errno state, and aliases. We call each typed summary fact a summary \emph{atom}: a single analyzer-level fact about one API behavior dimension, such as argument nullness, a return-value case, an errno effect, or an aliasing relation.
Atoms are the units that summary repair must preserve, add, remove, or rewrite.
If one atom is wrong, the analyzer takes the wrong path. Worse, the same symptom can require different summary-level edits: a missing errno warning may require adding a failure case, strengthening an existing case, or fixing a success return value. It is well documented that these summaries are error-prone~\cite{gopan2007lowlevel,li2022sediff}.

\subsection{Motivating Examples: Over/Under-Constrained Summaries}

We use two examples from real LLVM/CSA issues to illustrate why summary repair is a semantic repair task.

\subsubsection{False positive: over-constrained \code{getcwd}}
CSA historically encoded \code{getcwd} with an unconditional non-null constraint on its buffer argument. That constraint is correct for the ordinary mode, where the caller supplies a buffer, but it is too strong for the allocation mode, where real implementations accept a null buffer and let \code{getcwd} allocate storage~\cite{llvm135720,llvm141076}:

\begin{lstlisting}[style=CExample,language=C]
char *cwd = getcwd(NULL, 0);/* valid allocation idiom */
if (cwd) { printf("%s\n", cwd); free(cwd); }
\end{lstlisting}

Because the summary says \code{buf} must be non-null on every call, CSA reports a null-argument warning on this accepted idiom. The defect is a false positive: the analyzer rejects valid client code because the summary is too strong.

The repair is not ``delete a line.'' The analyzer still needs to model caller-provided buffers, but that behavior must become case-local rather than a global precondition. The following patch presents the repair at the level of summary atoms, abstracting away CSA-specific builder syntax:

\begin{lstlisting}[
  style=PatchDiffStyle
]
@@ Defective summary
  ArgConstraint(NotNull(ArgNo(0))) 
  // over-constrained
@@ Repaired summary
  .Case({NotNull(ArgNo(0)), RetEquals(ArgNo(0)), ...})
  // caller-provided buffer success
  .Case({IsNull(ArgNo(0)), NonZero(ArgNo(1)), IsNonNull(Ret), ...})
  // allocation-mode success
  .Case({IsNull(ArgNo(0)), NonZero(ArgNo(1)), IsNull(Ret), ...})
  // allocation-mode failure
\end{lstlisting}

A local deletion cannot express this change: the unconditional non-null atom must be moved into the caller-buffer cases, while the null-buffer allocation mode is guarded by the nonzero size argument and needs its own success and failure cases.
This example exposes the multi-atom composition problem: the repair must update several dependent facts together.

\subsubsection{False negative: under-specified errno behavior}
A weak summary can also hide client-side misuse. For \code{opendir}, the return value determines whether \code{errno} is meaningful: success returns a non-null \code{DIR *} and does not justify reading \code{errno}, while failure returns \code{NULL} and sets \code{errno}~\cite{posix2024}. Code that interprets \code{errno} before checking whether \code{opendir} returned \code{NULL} should therefore be flagged, because it may be reading stale state from a successful call:

\begin{lstlisting}[style=CExample,language=C]
DIR *d = opendir(path);
if (errno != 0)/* missing: check d == NULL first */
  report_error(errno);
\end{lstlisting}

With a correct summary, CSA can analyze the two paths separately: on the success path, \code{errno} is not checkable; on the failure path, \code{errno} is set. Without that split, the checker lacks the path condition needed to recognize the unchecked read, so the buggy client code passes silently. The defect is a false negative because the summary is too weak.

The repair must create the missing failure-return case and then attach the errno effect to that case (LLVM PR \#78079~\cite{llvm78079}). This example exposes operator ambiguity: the same missing-errno symptom requires different edits depending on whether the failure case already exists.

\subsubsection{Lessons from the examples}
Together, these examples show that counterexamples identify affected API behavior, but repairs must be expressed over typed summary facts.
For \fn{getcwd}, a global non-null precondition must become case-local behavior tied to caller-buffer and allocation modes.
For \fn{opendir}, a missing failure path must be introduced before the errno effect is meaningful.
Thus, summary repair requires more than editing code text: it must identify the affected fact, its dependencies, the polarity of the edit, and the template needed to realize the change.

\subsection{The Challenges of Summary Repair}
\label{sec:background-challenge}

These requirements motivate an intermediate representation (IR) that separates \emph{what} to repair from \emph{how} to realize the repair.
The IR captures the semantic decision: which summary facts should change, how they depend on other facts, and whether the edit adds, removes, or rewrites behavior.
Deterministic backends can then render these semantic edits in the analyzer's summary language, while validation probes check whether the generated code produces the expected analyzer behavior.
Without this separation, a repair attempt must combine semantic disambiguation, low-level code editing, and behavioral validation, making it easy to produce syntactically valid but semantically incomplete patches.

Such an IR therefore needs three properties:

\begin{itemize}
\item \textbf{Multi-atom composition.} A single repair may touch multiple interdependent atoms, such as parameter constraints, return ranges, errno state, and alias facts, that must remain mutually consistent.
Adding a failure case without updating the return constraint, or removing a precondition without adjusting related effects, can produce a syntactically valid but semantically broken summary. The IR therefore needs a dependency-aware atom graph.

\item \textbf{Structured representation.} Summaries are typed representations, such as records, case tables, and constraint sets, where field-level edits must be precise.
Free-form text editing may omit required fields, fail to remove contradictory old clauses, or introduce syntactic noise.
The IR therefore needs to represent edits as typed, field-level operations with explicit operands, enabling deterministic backends to render them in analyzer-specific syntax.

\item \textbf{Operator ambiguity.} Within the same defect family, multiple plausible repair operators may exist, and the correct choice depends on subtle semantic distinctions.
For example, a non-null parameter defect may require adding, removing, or conditionalizing a constraint, depending on whether the constraint is missing, spurious, or context-dependent.
The IR therefore needs typed operators whose applicability, effects, and semantic polarity are explicit.
\end{itemize}

These properties also explain why free-form LLM repair is unreliable for summary maintenance.
An LLM may identify the right intent but still update only part of the required facts, leave contradictory old clauses, or choose a plausible but wrong edit.
The \fn{opendir} case makes this risk concrete: an LLM may recognize that \code{errno} matters on error paths, but still attach an errno effect without first creating the failure-return case that makes the effect meaningful.
They motivate a repair system in which the LLM is responsible for semantic repair selection, the IR records that decision in a typed and checkable form, deterministic backends realize the repair, and validation probes accept only generated code with the expected analyzer behavior.
Section~\ref{sec:method} presents \tool{}, which instantiates this design as \ir{}, a typed IR for LLM-assisted repair and deterministic code generation.

\section{Method}
\label{sec:method}

\subsection{Problem and Overview}

\begin{figure*}[!t]
\centering
\includegraphics[width=0.95\linewidth]{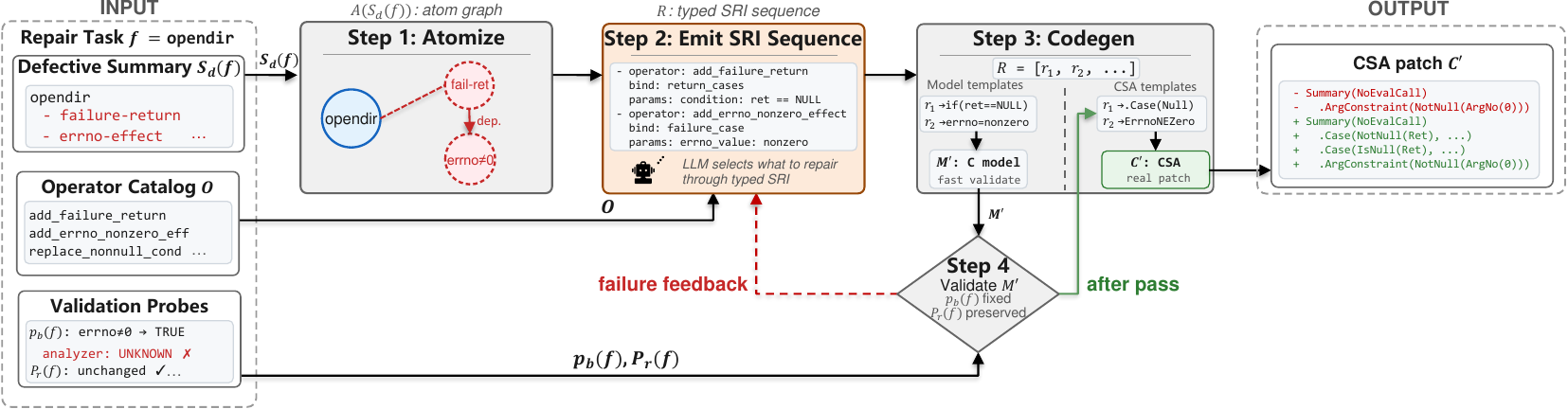}
\caption{Overview of \tool{}. Step~2 emits $R$, the \ir{} sequence: an ordered serialization of typed operator statements over the atom graph. Atomization, \ir{} well-typedness checks, deterministic code generation, and validation are system controlled. Step~3 translates the accepted \ir{} into a C model function $M'$ for fast probe validation and, after validation, into a CSA patch $C'$.}
\label{fig:pipeline}
\end{figure*}

Section~\ref{sec:background} used the \fn{opendir} false negative to illustrate how summary repair arises in analyzer maintenance.
In general, maintenance starts from a concrete counterexample, such as a false positive, missed warning, or regression-test failure: it identifies the affected API and observed analyzer behavior, but not the ordered summary edit.
For \fn{opendir}, adding an errno atom in isolation is not enough: the repaired summary must first introduce a failure-return atom and then attach the errno atom to that failure path.
\tool{} therefore starts from a function-level repair task rather than a C++ patch request.
The task connects a defective summary, probes that describe observable analyzer behavior, and a diagnosed defect family.

For a target function $f$, let $P(f)$ denote the probe set for the repair task and $\mathcal{F}$ the set of defect-family labels.
One probe, $p_b(f)\in P(f)$, exposes the defect; visible regression probes $P_r(f)\subseteq P(f)$ preserve existing behavior; hidden probes $P_h(f)\subseteq P(f)$ are used only in evaluation.
In the \fn{opendir} task, $f=\fn{opendir}$, $p_b(f)$ is the client pattern that reads \code{errno} before checking whether the return value is \code{NULL}. The summary $S_d(f)$ is defective because its atom graph lacks the failure-return atom needed before the errno atom can attach.
The family label $\phi(f)\in\mathcal{F}$ records that this task belongs to the errno-condition defect family.

\begin{definition}[Defective summary]
A repair task is centered on a target function $f$.
We use function-indexed notation for the task context: $S_d(f)$ is the defective summary, $p_b(f)$ is the probe that exposes the defect, $P_r(f)$ is the set of visible regression probes, and $\phi(f)\in\mathcal{F}$ is the diagnosed defect family.
A summary $S_d(f)$ is defective if one or more of its typed semantic atoms cause the summary to disagree with the expected analyzer outcome on $p_b(f)$.
The diagnosis label $\phi(f)$ identifies the semantic category of the defect, such as a nullness, return-value, or errno-condition family.
Since multiple repair operators may be applicable within the same family, \tool{} must choose the concrete operators, atom/site bindings, parameters, and ordering needed to add, remove, or refine semantic atoms.
When $f$ is clear from the context, we omit the argument $(f)$ and write $S_d$, $p_b$, $P_r$, and $\phi$.
\end{definition}

\begin{definition}[Validation probe]
A validation probe is a small program with an expected analyzer outcome.
For a task on function $f$, the validation-probe set $P(f)$ contains a defect-revealing probe $p_b(f)$, visible regression probes $P_r(f)$, and hidden probes $P_h(f)$.
The defect probe exposes the summary defect, visible regression probes must preserve their expected outcomes, and hidden probes are held out from prompts and used only in evaluation.
\end{definition}

With this task context, \tool{} asks the LLM to produce a typed \irfull{} (\ir{}) sequence over summary atoms rather than analyzer code.
The system checks the sequence, generates a C model function for fast probe validation, and accepts the repair only if the defect probe and visible regressions match their expected analyzer outcomes.
For accepted repairs covered by CSA templates, \tool{} then materializes a CSA C++ patch candidate.
\tool{} uses the family label and counterexample to produce and validate a typed repair decision: it must identify which repair operators, atom/site bindings, parameters, and ordering realize the fix.
The same family often contains several plausible edits: a missing errno effect may require first creating a failure-return case, while a wrong non-null constraint may require removal, addition, or conditionalization.

Figure~\ref{fig:pipeline} summarizes the four-stage workflow.
First, \tool{} converts the defective summary into a dependency graph of summary atoms.
Second, the LLM produces a YAML serialization of an \ir{} sequence using the operator catalog.
The system parses and checks that \ir{} before code generation.
Third, deterministic code generation emits a C model function $M'$ for fast validation.
Fourth, \fn{Validate} accepts the repair only when analyzing $M'$ makes the defect probe and all visible regression probes match their expected outcomes.
The same accepted \ir{} sequence is then materialized as a CSA C++ patch $C'$ after validation.
If validation fails, the concrete probe feedback is appended to the next repair attempt.

\subsection{Summary Atom Representation}

The atom graph is the bridge between analyzer-specific summary syntax and analyzer-independent repair decisions.
It records the semantic facts that matter for repair while hiding incidental builder syntax.
This abstraction enables the LLM to reason over \op{failure-return}, \op{errno-nonzero}, and \op{nonnull-param} facts instead of brittle C++ builder expressions.
In the \fn{opendir} example, \op{failure-return} and \op{errno-nonzero} are two atom kinds in the kind universe $\mathcal{K}$.

\begin{definition}[Summary atom graph]
A summary $S$ is represented as an atom graph $A(S)=(V,E)$.
Each atom $a\in V$ is a typed semantic fact
\[
\langle \mathit{kind},\; \mathit{function},\; \mathit{parameters} \rangle
\]
where $\mathit{kind}\in\mathcal{K}$ ranges over types such as \op{nonnull-param}, \op{errno-nonzero}, and \op{return-value-condition}.
Each edge $e\in E$ records a \emph{dependency}: one atom requires another to be meaningful.
For example, an \op{errno-nonzero} atom attached to a failure case depends on a \op{return-value-condition} atom that distinguishes that failure path.
These dependency edges are what make repair a \emph{composed} edit rather than a set of independent patches: adding an errno effect without first creating the failure path it attaches to produces a syntactically valid but semantically empty summary.
\end{definition}

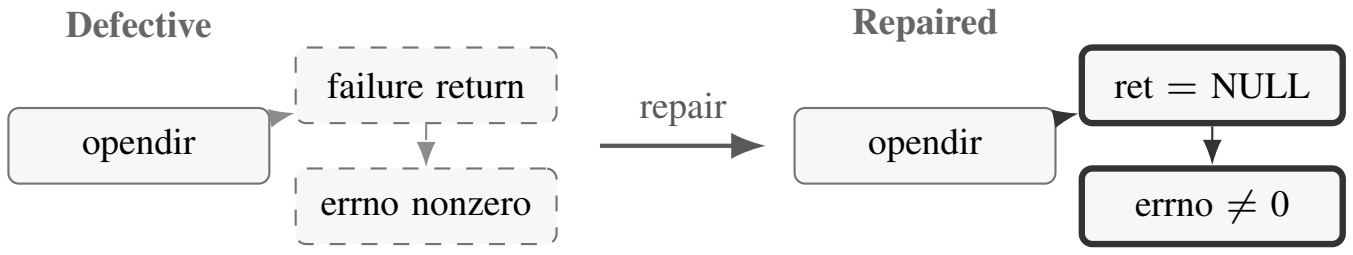
\begin{figure}[t]
\centering
\begin{tikzpicture}[
  >=Latex,
  font=\scriptsize,
  base/.style={draw=black!55, rounded corners=2pt, minimum height=0.5cm, text width=1.55cm, align=center, inner sep=2.5pt, fill=gray!6},
  miss/.style={base, dashed},
  new/.style={base, very thick, draw=black!80},
  hdr/.style={font=\scriptsize\bfseries, text=black!60}
]
\node[hdr] at (0, 1.05) {Defective};
\node[base] (d0) at (0, 0.25) {opendir};
\node[miss] (d1) at (1.9, 0.65) {failure return};
\node[miss] (d2) at (1.9, -0.15) {errno nonzero};
\draw[->, dashed, black!45] (d0) -- (d1);
\draw[->, dashed, black!45] (d1) -- (d2);

\draw[->, thick, black!65] (3.05, 0.25) -- (4.15, 0.25)
  node[midway, above, font=\scriptsize] {repair};

\node[hdr] at (5.2, 1.05) {Repaired};
\node[base] (r0) at (5.2, 0.25) {opendir};
\node[new] (r1) at (7.1, 0.65) {ret $=$ NULL};
\node[new] (r2) at (7.1, -0.15) {errno $\neq$ 0};
\draw[->, black!80] (r0) -- (r1);
\draw[->, black!80] (r1) -- (r2);
\end{tikzpicture}
\caption{Atom-graph view of the running \fn{opendir} example. Dashed nodes are missing in the defective summary; bold nodes are added by repair. Repair creates the failure-return atom first, then attaches the errno atom.}
\label{fig:atom-graph}
\end{figure}

For \fn{opendir}, the defective summary lacks both a failure-return atom and the errno atom that attaches to that failure path.
Figure~\ref{fig:atom-graph} shows the graph-level change.
The key point is that the errno effect is not independent: it is meaningful only after a failure case exists.
This dependency directly determines the required operator ordering: \op{add-failure-return} must precede \op{add-errno-nonzero-effect} because the errno atom depends on the failure case.

In the CSA instantiation, atomization strips away builder syntax and records the semantic constraint:
\begin{lstlisting}[style=PatchDiffStyle]
- ArgConstraint(NotNull(ArgNo(0)))
+ <nonnull_param, getcwd, arg=0>
\end{lstlisting}

\subsection{\irfull{} (\ir{})}

\begin{definition}[Repair operator]
Let $\mathcal{N}$ be operator names, $\mathcal{R}$ binding roles, $\mathcal{T}$ parameter types, $\mathcal{V}$ typed parameter values, and $\mathcal{L}$ summary sites.
An operator $o\in O$ is a typed transformation
\[
o=\langle \mathit{name},\; \mathit{roles},\; \mathit{paramTypes},\; \mathit{applicability},\; \mathit{effect}\rangle .
\]
Here, $\mathit{name}\in\mathcal{N}$, $\mathit{roles}\subseteq\mathcal{R}$ specifies the atom or summary-site bindings required by the operator, $\mathit{paramTypes}$ maps parameter names to types in $\mathcal{T}$, $\mathit{applicability}$ is a predicate over the current atom graph, bindings, and parameters, and $\mathit{effect}$ returns the updated atom graph.
\end{definition}

\begin{definition}[\irfull{}]
Given an initial atom graph $A^{(0)}=A(S_d(f))$ and an operator catalog $O$, an \ir{} sequence is an ordered sequence
\[
R=[r_1,\ldots,r_k],
\]
where each statement is
\[
r_i=\langle o_i,\beta_i,\theta_i\rangle,\quad o_i\in O.
\]
For the current graph $A^{(i-1)}=(V^{(i-1)},E^{(i-1)})$, the binding map $\beta_i:\mathit{roles}(o_i)\to V^{(i-1)}\cup\mathcal{L}$ maps operator roles to atoms or summary sites, and $\theta_i$ assigns each declared parameter a value in $\mathcal{V}$ with the declared type.
A statement is well typed when the operator exists in $O$, all required bindings and parameters are present with the declared types, and
\[
\mathit{applicability}_{o_i}(A^{(i-1)},\beta_i,\theta_i)
\]
holds.
Applying the statement yields
\[
A^{(i)}=\mathit{effect}_{o_i}(A^{(i-1)},\beta_i,\theta_i).
\]
The \ir{} sequence is well typed when every statement is well typed in sequence.
The summary-level repair denoted by $R$ is
\[
S_R=\fn{Apply}(S_d(f),R).
\]
\end{definition}

\ir{} defines the repair decision that the LLM may express; analyzer behavior is checked by translating \ir{} into generated code and validating that code on probes.

\begin{definition}[Counterexample-validated summary repair]
Given a current task $(f,S_d(f),p_b(f),P_r(f),\phi(f))$ and an operator catalog $O$, \tool{} constructs a well-typed \ir{} sequence $R=[r_1,\ldots,r_k]$ denoting a summary-level repair $S_R=\fn{Apply}(S_d(f),R)$.
The sequence $R$ is translated deterministically into a validation model function $M'=\fn{GenerateModelFunction}(S_d(f),R)$ and is accepted when:
\begin{enumerate}
  \item \emph{Defect fix:} the analyzer output on $p_b(f)$ matches the expected fixed probe outcome, and
  \item \emph{Regression preservation:} all probes in $P_r(f)$ preserve their expected analyzer outcomes.
\end{enumerate}
For supported CSA summary templates, the same accepted sequence $R$ is translated into a patch candidate $C'=\fn{GenerateCSAPatch}(S_d(f),R)$.
\end{definition}

\begin{algorithm}[t]
\caption{Counterexample-validated summary repair}
\label{alg:repair}
\begin{algorithmic}[1]
\REQUIRE task $(f,S_d(f),p_b(f),P_r(f),\phi(f))$, operator catalog $O$
\STATE $A \leftarrow \fn{Atomize}(S_d(f))$
\STATE $\mathit{fb} \leftarrow \emptyset$
\FOR{$i=1$ \textbf{to} $K$}
  \STATE $R \leftarrow \fn{SelectIR}(A, O, \phi(f), \mathit{fb})$
  \IF{$\fn{WellTyped}(R, A, O)$}
    \STATE $M' \leftarrow \fn{GenerateModelFunction}(S_d(f), R)$
    \IF{$\fn{Validate}(M', p_b(f), P_r(f))$}
      \STATE $C' \leftarrow \fn{GenerateCSAPatch}(S_d(f), R)$ if a CSA patch template applies; otherwise $\bot$
      \RETURN $(M', C')$
    \ENDIF
    \STATE $\mathit{fb} \leftarrow \fn{ValidationFailure}(M', p_b(f), P_r(f))$
  \ELSE
    \STATE $\mathit{fb} \leftarrow \fn{TypeError}(R)$
  \ENDIF
\ENDFOR
\RETURN failure
\end{algorithmic}
\end{algorithm}

\subsection{Repair Operator Catalog}

The operator catalog defines the instruction set of \ir{}.
Each operator is an add, remove, replace, or refine action over summary atoms, with explicit roles, parameter types, applicability conditions over the current atom graph, and atom-level effects.
In the CSA instantiation, these actions cover the summary-behavior dimensions that CSA summaries encode: nullness, return cases, errno effects, branches, resources, buffers, stream state, and precision-preserving edits~\cite{llvmstdchecker}.

Table~\ref{tab:operators} lists the 26 operators used in our CSA instantiation.
The grouping makes explicit the semantic distinctions needed when the same observed failure admits several valid-looking edits, such as adding a failure return, adding a success return, or conditionalizing an existing non-null constraint.

In the running example, \fn{opendir} needs a failure-return condition before the errno effect can attach; in general, the right operator combination depends on both the diagnosed family $\phi$ and the existing atom context.

\subsection{\ir{} Serialization for the LLM}

\ir{} is serialized for the LLM as short YAML.
YAML is the concrete syntax; the accepted object is the \ir{} sequence defined above.
The LLM receives the atomized summary, the defect-family label $\phi$, available operator descriptions, and any validation feedback from earlier attempts.
The system parses the YAML into \ir{} statements, checks operator names, bindings, parameter types, and applicability, and only then invokes code generation.
We write operator names with hyphens in prose and tables, and serialize the same names with underscores in YAML.
For example, \op{add-errno-nonzero-effect} is serialized as \code{add\_errno\_nonzero\_effect}.

For \fn{opendir}, the missing failure path and missing errno atom require two ordered \ir{} statements:
\begin{lstlisting}[language=YAML]
- operator: add_failure_return
  bind:
    function: opendir_model
    site: return_cases
  params:
    condition: ret == NULL
- operator: add_errno_nonzero_effect
  bind:
    function: opendir_model
    case: failure
  params:
    errno_value: nonzero
\end{lstlisting}

The first statement binds \op{add-failure-return} to the return-case site of \fn{opendir}; the second binds \op{add-errno-nonzero-effect} to the failure case introduced by the first statement.
The sequence is well typed only in this order because the errno statement's precondition requires a failure case in the current atom graph.

YAML is chosen for the LLM-facing syntax for three reasons.
First, it is directly parseable into \ir{} statements, so unknown operators, missing bindings, and mistyped parameters are rejected before code generation.
Second, it forces the LLM to commit to concrete operator identities, bindings, parameters, and ordering rather than hedging in prose.
Third, the parsed \ir{} serves as an audit trail: each accepted repair records exactly which operators were selected and in what order, making the repair decision inspectable by maintainers.

\begin{table}[htb]
\centering
\caption{Operator catalog used by \ir{} for CSA instantiation (26 Ops), grouped by semantic dimensions exposed by the atom graph.}
\label{tab:operators}
\scriptsize
\setlength{\tabcolsep}{3pt}
\begin{tabular}{@{}p{0.36\columnwidth}p{0.58\columnwidth}@{}}
\toprule
\textbf{Operator} & \textbf{Semantic effect} \\
\midrule
\multicolumn{2}{@{}l}{\textit{Nullness}} \\
\op{remove-nonnull} & Remove/localize over-broad global non-null constraint \\
\op{add-nonnull} & Add non-null parameter constraint \\
\op{replace-nonnull-cond} & Replace unconditional non-null with conditional \\
\midrule
\multicolumn{2}{@{}l}{\textit{Return}} \\
\op{add-failure-return} & Add failure return-value condition \\
\op{add-success-return} & Add success return-value condition \\
\op{fix-success-return} & Fix incorrect success return condition \\
\op{widen-return} & Widen return-value range \\
\op{add-ret-val-branch} & Add branch on return value \\
\op{add-null-ret-branch} & Add null-return branch \\
\op{add-return-cond} & Add general return condition \\
\op{add-failure-ret-val} & Add failure-case return value \\
\op{add-success-ret-val} & Add success-case return value \\
\midrule
\multicolumn{2}{@{}l}{\textit{Errno}} \\
\op{add-errno-nonzero-effect} & Attach errno-nonzero to failure case \\
\midrule
\multicolumn{2}{@{}l}{\textit{Branch}} \\
\op{remove-failure-case} & Remove failure Case block \\
\op{keep-failure-case} & Keep failure Case, remove others \\
\op{remove-success-case} & Remove success Case block \\
\op{replace-failure-set} & Replace failure case set \\
\midrule
\multicolumn{2}{@{}l}{\textit{Resource}} \\
\op{add-fresh-resource} & Model fresh resource allocation \\
\op{add-output-alloc} & Model output-buffer allocation \\
\op{add-realloc} & Model reallocation semantics \\
\op{add-non-alias} & Add non-aliasing constraint \\
\midrule
\multicolumn{2}{@{}l}{\textit{Buffer}} \\
\op{replace-invalid-range} & Adjust buffer invalidation range \\
\midrule
\multicolumn{2}{@{}l}{\textit{Stream}} \\
\op{add-stream-pre} & Add stream precondition \\
\op{add-stream-trans} & Add stream state transition \\
\op{remove-stream-effect} & Remove stream side effect \\
\midrule
\multicolumn{2}{@{}l}{\textit{Precision}} \\
\op{preserve-unwritten} & Preserve unaffected summary-atom semantics \\
\bottomrule
\end{tabular}
\end{table}

\subsection{Deterministic \ir{}-to-Code Translation}

The code-generation principle is one \ir{} sequence, two generated code forms.
From the same well-typed \ir{} sequence, \tool{} emits a C model function for fast validation and, for supported CSA summary templates, a CSA C++ patch candidate for source-level validation.

The first output is a C model function.
Model functions emulate summary behavior with ordinary C constructs: non-null attributes, branches for success/failure cases, assignments to \code{errno}, and symbolic relations that CSA can reason about through standard constraint reasoning~\cite{cadar2013symbolic}.
This backend keeps the repair loop cheap because each candidate is checked by running \code{clang --analyze} on a small probe, taking seconds rather than the minutes needed to rebuild patched CSA source.

The second output is a CSA C++ patch candidate.
In \stdchecker, summary definitions follow regular builder patterns, enabling deterministic edit templates~\cite{llvmstdchecker}.
Representative \ir{}-to-CSA code-generation templates include:
\begin{lstlisting}[style=PatchDiffStyle]
@@ replace-nonnull-cond
- ArgConstraint(NotNull(ArgNo(N)))
+ ArgConstraint(NotNullBuffer(ArgNo(N), ArgNo(M)))

@@ add-failure-return + add-errno-nonzero-effect
+ .Case(IsNull(Ret), ErrnoNEZeroIrrelevant, ...)

@@ add-return-cond
+ .Case(ComparisonConstraint(ArgNo(N), Ret, ...), ...)
\end{lstlisting}

For \fn{opendir}, the same accepted \ir{} creates a model function that returns NULL on failure and sets errno, and a CSA patch candidate that inserts the corresponding failure \code{Case}.

The two codegen backends consume the same \ir{} but dispatch it to different template families, differing in target language and validation cost.
The model-function backend emits portable C that any \code{clang --analyze} invocation can check, making it suitable for rapid iteration~\cite{clangsa}.
The CSA-patch backend emits C++ builder expressions that match the internal API of \stdchecker, requiring a full LLVM rebuild and regression-suite run to validate but producing a concrete patch for maintainer review.
Because both backends consume the same \ir{}, the CSA patch is generated from the same atom-level repair decision validated by the model-function backend.
Patch-level validation is performed outside the repair loop, keeping each iteration at seconds-scale cost.

\subsection{Validation and Iterative Refinement}

Validation reruns the analyzer on three probe types.
\emph{Defect probes} check that the analyzer reaches the expected fixed analyzer outcome, e.g., on the modeled failure branch of \fn{opendir}, \clangeval\code{(errno\,!=\,0)} produces TRUE.
\emph{Regression probes} check that previously expected outcomes are preserved.
\emph{Hidden probes} are held out from prompts and used only for evaluation.

Validation accepts an \ir{} sequence $R$ only when
\[
\fn{Validate}(M',\, p_b(f),\, P_r(f)) = \text{true},
\]
where $M'=\fn{GenerateModelFunction}(S_d(f), R)$.
This predicate establishes probe-level conformance over the visible probes: it compares the analyzer outcomes observed on $M'$ with the expected outcomes recorded for $p_b(f)$ and $P_r(f)$.

A repair passes only if the defect probe matches the expected fixed analyzer outcome and all visible regression probes preserve their expected outcomes, following regression-preserving test methodology~\cite{rothermel1997safe}.
When validation fails, \tool{} summarizes the failed probe, expected and actual analyzer output, and any \ir{} typing or code-generation diagnostics, then asks the LLM to revise its \ir{} serialization.
The feedback is structured: it names which probe failed, what the analyzer produced instead of the expected output, and which typing or codegen step failed.
This structured feedback avoids the ambiguity of free-text error messages and gives the LLM a concrete signal about what to change.

In the running example, if \op{add-errno-nonzero-effect} appears before the failure-return statement, the \ir{} sequence is rejected as ill typed because the required failure case is absent.
If the failure-return statement is omitted entirely, the generated model function has no failure branch carrying the errno effect, and validation reports that \clangeval\code{(errno\,!=\,0)} remains UNKNOWN.
This feedback is passed to the next repair attempt, which can then add the missing failure-return operator before attaching the errno effect.
The iteration limit $K$ is set to 5, and each iteration uses model-function validation rather than rebuilding patched CSA source.

\section{Evaluation}
\label{sec:evaluation}

We evaluate three research questions and one stress test:
\begin{itemize}
  \item \textbf{RQ1: Repair effectiveness and robustness.} Does LLM repair through \ir{} with deterministic code generation outperform free-form LLM code repair, and do accepted repairs pass held-out probe variants within the observed defect taxonomy?
  \item \textbf{RQ2: \ir{} typed interface.} How much does the full \ir{} typed interface contribute beyond deterministic codegen with a checked repair vocabulary and parameter schema?
  \item \textbf{RQ3: CSA patch and full regression-suite validation.} Do accepted \ir{} sequences produce CSA patch candidates that pass source-level LLVM validation and the full CSA regression suite?
  \item \textbf{Stress test: Multi-defect composition.} Does repair through \ir{} compose across same-function defect combinations at the probe-validated model-function level?
\end{itemize}

\paragraph*{Validation layers} RQ1--RQ2 use the model-function backend: \tool{} translates each selected \ir{} sequence into a C model function and checks it with CSA-style probes. RQ3 uses the CSA-patch backend: the same accepted \ir{} sequence is translated into a real CSA C++ patch candidate, applied to an isolated LLVM~22.x validation checkout for that task, and checked with task-specific analyzer validation plus the full CSA \code{check-clang-analysis} regression suite~\cite{clangsa}.

\subsection{Benchmark and Setup}

Each single-defect benchmark task contains a defective CSA summary-template instance, a diagnosed defect family, a target atom-level repair, visible validation probes, hidden semantic-variant probes, and a C model function for fast validation. We constructed the single-defect benchmark from two sources. First, we mined real LLVM/CSA issue--pull-request histories for changes to CSA summary atoms. We queried the LLVM GitHub issue and pull-request API with CSA- and summary-related keywords and labels~\cite{githubrest}, then manually inspected candidate discussions, diffs, and regression tests. We retained changes whose patches modified summary atoms, such as argument constraints, return cases, errno effects, resource facts, aliasing facts, or buffer facts; used the pre-fix summary as the defective instance; and used the human summary change to label the target atom-level repair. Second, we built reverse-mutated tasks from correct CSA summary templates by applying one inverse CSA atom edit while leaving the remaining atom context unchanged: removing an atom expected by the repair, inserting an atom that should be removed, or restoring the pre-repair predicate, value, or range for a rewrite. The target repair is the corresponding add, remove, or replace/refine atom edit.

The resulting single-defect benchmark contains 136 tasks: 58 real-history tasks and 78 reverse-mutated tasks spanning 14 defect families. These tasks cover CSA summary-behavior dimensions including nullness, return cases, errno effects, branches, resources, buffers, stream state, and precision-preserving edits; 11 families have multiple plausible repairs, and 39 tasks require more than one atom edit. For every task, the defect probe and visible regression probes drive validation, while hidden probes are held out for robustness evaluation; both encode analyzer outcomes for the target behavior, while hidden probes exercise the same constraint through distinct code paths. Outcomes on the defect probe and visible regression probes determine the main pass/fail rates. Atom-level labels provide secondary precision/recall diagnostics over operator labels; they do not measure bindings, parameters, applicability, dependency ordering, or final analyzer behavior.

The stress test extends this construction to 151 multi-defect tasks that combine 2--3 same-function defects from distinct families and check their joint repaired behavior with unchanged catalog and codegen templates. The main single-defect experiments use DeepSeek v4-pro~\cite{deepseek2024v4}, GLM-5.1~\cite{glm2026glm51}, and GPT-5.5~\cite{openai2026gpt55}, temperature~0.7, and five attempts per task. We use three recent LLMs from different providers to reduce single-model bias. \code{pass@1} is first-attempt success; \code{pass@5} is success within five attempts~\cite{chen2021codex}. All variants share the same defective instance, validation protocol, and attempt budget, but differ in output form: free-form code writes the C model function directly; no-catalog must write YAML repair-action names without the operator catalog's semantic guidance; schema-only exposes names and fields but not preconditions, effects, dependency semantics, or examples; \tool{} selects well-typed \ir{} statements from the full catalog.

\subsection{RQ1: Repair Effectiveness}

\begin{figure}[t]
\centering
\includegraphics[width=\columnwidth]{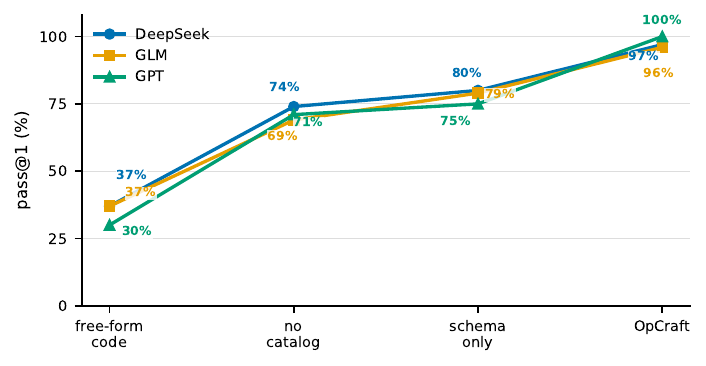}
\caption{Single-defect pass@1 across the four LLM output forms: free-form code, no-catalog YAML actions, schema-only \ir{} serialization, and the full \tool{} \ir{}. Each line is one LLM.}
\label{fig:rq1-stepwise}
\end{figure}

Table~\ref{tab:main-results} reports the main single-defect repair result. For RQ1, the central comparison is free-form C model-function repair versus \ir{} with deterministic codegen in the same model-function backend: free-form repair reaches 30\%--37\% pass@1, while \tool{} reaches at least 96\% across all three LLMs. Routing repair through \ir{} statements and deterministic codegen yields $2.6\times$ higher success rate for DeepSeek (37\%$\to$97\%), $2.6\times$ for GLM (37\%$\to$96\%), and $3.3\times$ for GPT-5.5 (30\%$\to$100\%) over free-form repair. Figure~\ref{fig:rq1-stepwise} visualizes the four output forms shared by the single-defect and multi-defect experiments. The result supports the architecture-level design principle: \ir{} with deterministic code generation is more reliable than free-form code generation for LLM-based summary repair.

\begin{table}[t]
\centering
\caption{Single-defect benchmark results on 136 tasks.}
\label{tab:main-results}
\setlength{\tabcolsep}{4pt}
\scriptsize
\begin{tabular}{@{}lcccc@{}}
\toprule
\textbf{Variant} & \textbf{pass@1 (\%)} & \textbf{pass@5 (\%)} & \textbf{op.\ prec. (\%)} & \textbf{op.\ rec. (\%)} \\
\midrule
\multicolumn{5}{@{}l}{\textbf{DeepSeek v4-pro}} \\
\cmidrule(lr){1-5}
free-form code & 37 & 55 & n/a & n/a \\
no catalog & 74 & 85 & 24 & 29 \\
schema only & 80 & 83 & 93 & 87 \\
\tool{} & 97 & 99 & 92 & 88 \\
\midrule
\multicolumn{5}{@{}l}{\textbf{GLM-5.1}} \\
\cmidrule(lr){1-5}
free-form code & 37 & 54 & n/a & n/a \\
no catalog & 69 & 85 & 40 & 52 \\
schema only & 79 & 81 & 94 & 89 \\
\tool{} & 96 & 100 & 94 & 90 \\
\midrule
\multicolumn{5}{@{}l}{\textbf{GPT-5.5}} \\
\cmidrule(lr){1-5}
free-form code & 30 & 38 & n/a & n/a \\
no catalog & 71 & 79 & 21 & 21 \\
schema only & 75 & 76 & 85 & 81 \\
\tool{} & 100 & 100 & 94 & 89 \\
\bottomrule
\end{tabular}
\end{table}

\paragraph*{Repair quality by task provenance} The 136 tasks span two provenances: 58 real-history upstream changes and 78 reverse-mutated templates. Free-form repair scores far lower on reverse-mutated tasks (10\%--21\%) than on real-history tasks (57\%--66\%), showing that controlled single-atom edits inside otherwise-correct templates are not trivially recoverable by unconstrained regeneration. On the real-history subset, whose defects come from independent upstream LLVM/CSA changes, \tool{} reaches 93\%--100\% pass@1 versus 57\%--66\% for free-form, a $1.45$--$1.76\times$ higher repair success rate.

\paragraph*{Hidden-probe robustness} Hidden probes test held-out probe variants within the observed defect taxonomy (intermediate assignments, value swaps, alternative conditions, equivalent API calls) that exercise the same analyzer constraint through distinct code paths. \tool{} achieves 100\% hidden pass conditional on visible success across all three LLMs, while free-form code reaches 94\%--96\%. The unconditional joint rate (visible and hidden over the benchmark) is 99\%--100\% for \tool{} versus 36\%--53\% for free-form code.

\begin{framed}
\textbf{Answer to RQ1.} Repair through \ir{} consistently beats free-form repair. Routing LLM-based repair through \ir{} statements and deterministic codegen raises pass@1 from 30\%--37\% to 96\%--100\%. On the real-history subset alone, whose defects originate from independent upstream changes, \ir{} repair still reaches 93\%--100\%, a $1.45$--$1.76\times$ higher repair success rate over free-form. Accepted repairs also remain robust on held-out probe variants.
\end{framed}

\subsection{RQ2: \ir{} Typed Interface}

Table~\ref{tab:main-results} also evaluates whether the semantic layer of \ir{} is load-bearing beyond checked vocabulary and schema.
The no-catalog variant isolates deterministic codegen from the typed catalog: it receives the same task context and validation protocol, but must invent repair-action names for YAML-driven codegen. This raises pass@1 over free-form code to 69\%--74\%, but remains well below full \tool{} because unsupported actions are rejected before code generation and wrong-granularity actions fail validation. The schema-only variant then tests whether checked vocabulary and parameter syntax are sufficient: it exposes legal operator names and YAML fields, but omits preconditions, effects, dependency semantics, or examples. Schema-only reaches 75\%--80\% pass@1 and moderate-to-high operator-label precision/recall, but still trails full \tool{} at 96\%--100\%.

Together, these results show that choosing plausible operator names is not enough.
Schema-only often selects labels that match the canonical operator vocabulary, but it still fails when bindings, parameters, path context, applicability conditions, or dependency ordering are wrong.
The remaining gap to \tool{} is 17--25 percentage points across the three LLMs.
Thus, the typed semantic layer of \ir{} contributes repair guidance beyond a structured output format: it exposes the applicability, effects, dependencies, and ordering needed to construct semantically appropriate repair sequences.

\begin{framed}
\textbf{Answer to RQ2.} The typed semantic layer of \ir{} is load-bearing. Deterministic codegen and YAML schemas alone improve over free-form repair, but schema-only repair still reaches only 75\%--80\% pass@1. Full typed operators raise pass@1 to 96\%--100\%, showing that checked names and fields still need applicability, effects, dependency semantics, and ordering for reliable repair selection.
\end{framed}

\subsection{RQ3: CSA Patch and Full Regression-Suite Validation}

RQ3 validates the handoff from the model-function backend to the CSA-patch backend. It uses the GPT-5.5 \tool{} repair set from Table~\ref{tab:main-results}, whose \ir{} sequences are accepted for all 136 tasks under model-function validation. For each accepted \ir{} sequence, \tool{} emits one real CSA C++ patch candidate for \stdchecker{}. Source-level validation applies that candidate to an isolated LLVM~22.x validation checkout for the task, checks the task-specific analyzer behavior, and runs the full CSA \code{check-clang-analysis} regression suite on the repaired source tree. All 136 accepted \ir{} sequences (100\%, 136/136) produced patch candidates, applied cleanly, passed task-specific source-level analyzer checks, and passed \code{check-clang-analysis}; no generated patch failed, errored, or was skipped.

Representative source-level cases include false-positive eliminations (\code{getcwd}, \code{setsockopt}), false-negative reductions (\code{opendir}, \code{fdopen}, \code{realpath}, \code{fflush}), and errno-condition tasks that pass regression probes and \clangeval{} constraint checks, the same assertion-based validation used in upstream CSA regression tests~\cite{clangsa}. As a representative match, our \code{getcwd} repair matches the key summary edit in the committer-authored fixes (PRs~\#135720/\#141076)~\cite{llvm135720,llvm141076}: \tool{} selected \op{remove-nonnull}, removing the over-broad global \code{NotNull} constraint while preserving and localizing the corresponding case-local null-buffer behavior in the CSA patch candidate.

\begin{framed}
\textbf{Answer to RQ3.} In this evaluation, all 136 accepted GPT-5.5 \ir{} sequences materialized as real CSA C++ patch candidates: each candidate applied cleanly to an isolated per-task LLVM~22.x checkout, passed its task-specific source-level analyzer check, and passed the full \code{check-clang-analysis} regression suite. The load-bearing result is per-task CSA patch materialization and regression preservation for repairs first accepted by model-function validation.
\end{framed}

\subsection{Stress Test: Multi-Defect Repair}
\label{sec:rq-multidefect}

Maintainers often modify several summary atoms for the same function across its history. To stress-test whether \ir{} composes across defects at the model-function level, we built a 151-task multi-defect benchmark by combining 2--3 same-function defects from distinct families: 68 controlled synthetic combinations and 83 real-history-derived combinations whose component atom edits are attested by independent upstream changes. Each task uses defect, visible regression, and hidden probes for the joint repaired behavior. The pipeline must select the correct \ir{} statements, bind each to the correct atom site, and respect dependency ordering so later edits do not erase earlier ones, using the typed catalog and codegen templates unchanged from the single-defect setting.

\begin{table}[t]
\centering
\caption{Multi-defect stress test on 151 tasks, one attempt per task.}
\label{tab:multidefect}
\scriptsize
\setlength{\tabcolsep}{2pt}
\resizebox{\columnwidth}{!}{%
\begin{tabular}{@{}lcccc@{}}
\toprule
\textbf{Model} & \textbf{free-form code (\%)} & \textbf{no catalog (\%)} & \textbf{schema only (\%)} & \textbf{\tool{} (\%)} \\
\midrule
DeepSeek v4-pro & 45.0 & 20.5 & 41.7 & 98.7 \\
GLM-5.1 & 36.4 & 21.2 & 55.0 & 98.7 \\
GPT-5.5 & 43.7 & 33.1 & 43.0 & 99.3 \\
\bottomrule
\end{tabular}
}
\end{table}

\paragraph*{Results} Table~\ref{tab:multidefect} summarizes visible pass@1 on the 151 multi-defect tasks. \tool{} achieves 98.7\%--99.3\% for the three stress-test LLMs: DeepSeek v4-pro 98.7\%, GLM-5.1 98.7\%, and GPT-5.5 99.3\%. Schema-only reaches only 41.7\%--55.0\%, showing that checked names and YAML fields do not by themselves support multi-atom composition. No-catalog degrades below even free-form code (e.g., DeepSeek 20.5\% vs.\ 45.0\%) because inventing action names becomes brittle when several edits must be composed: unsupported or wrong-granularity actions in any component defect can invalidate the whole sequence.

\paragraph*{Answer to stress test.} \ir{} composes across same-function defect combinations at the probe-validated model-function level. \tool{} remains strong on multi-defect tasks, while free-form, no-catalog, and schema-only variants stay far below it. The single-defect repair story therefore extends to composition, not just isolated atoms.

\section{Related Work}
\label{sec:related}

\paragraph*{API specification and summary inference}
Prior work infers API specifications from source code, documentation, or traces, including failure-return values~\cite{acharya2009mining,kang2016apex,defreez2019eesi,chapman2025eesillm}, taint, aliasing, resource, annotation, and points-to facts~\cite{chibotaru2019taint,dainfer2024,doc2spec2009,lamed2025,specguru2026}, and likely invariants~\cite{ernst2001daikon}. Production analyzers also use maintained model layers: Infer uses procedure summaries, CodeQL packages reusable library and data-flow models, and Cppcheck exposes library summary configurations~\cite{calcagno2015infer, codeqlmodels, cppcheckmanual}. These efforts focus on generating, using, or improving specifications or models. \tool{} addresses a different maintenance problem: repairing an existing, mostly correct analyzer summary given a defect-revealing counterexample.

\paragraph*{LLMs for static analysis}
LLM-assisted static-analysis work refines Semgrep rules~\cite{rulerefiner2025,semgrep}, synthesizes checkers~\cite{knighter2025}, infers CodeQL taint specifications~\cite{iris2025}, repairs static-analysis alerts~\cite{xiao2026predicatefix}, or classifies and repairs warnings through agents~\cite{joos2025codecureagent}. These systems operate on rules, synthesized checkers, inferred specifications, or warning-level fixes. \tool{} instead repairs an existing summary model that guides path-sensitive symbolic execution: the LLM produces \ir{} over summary atoms, and deterministic code-generation backends translate \ir{} into validation code and patches~\cite{cadar2013symbolic}.

\paragraph*{Template-guided program repair}
Constraint- and template-based repair synthesizes program patches from specifications, tests, or learned patterns~\cite{semfix2013,spr2015,long2016prophet,mechtaev2016angelix,kim2013par}. Recent LLM-era repair uses templates, prompting, mutation, bytecode repair, or broad APR evaluation to improve code-level patch generation~\cite{repairllama2024,chatrepair2024,martinez2019astor,huang2025template,ghanbari2019practical,zhang2023survey,zhang2026llm4apr,monperrus2020automatic}. These approaches repair ordinary program code or code-level edits. \tool{} targets a typed analyzer-summary representation: the LLM outputs only a YAML serialization of \ir{} statements, while summary-specific atoms, operator preconditions, deterministic code generation, and analyzer validation control the repair.

\paragraph*{Analyzer maintenance and repair methodology}
Analyzer configuration and suppression mechanisms can tune reporting behavior, such as CodeQL query/model configuration~\cite{codeqlmodels} or Cppcheck suppressions and library configurations~\cite{cppcheckmanual}, but they do not repair the underlying semantic model. Analyzer testing and differential fuzzing~\cite{zitser2004testing,li2022sediff} expose analyzer inconsistencies but stop at detection, whereas \tool{} proceeds to repair. CSA validates summary fixes with regression programs~\cite{clangsa}; \tool{} follows this validation practice while expressing semantic repair decisions through \ir{}. CEGIS~\cite{solc2006}, CEGAR~\cite{clarke2000cegar}, and Coccinelle~\cite{padioleau2008coccinelle} motivate validation-guided and pattern-based change, but \tool{} applies these ideas to summary facts through \ir{} statements and deterministic summary generation.

\section{Discussion and Threats to Validity}
\label{sec:discussion}

\paragraph*{Construct validity}
The measurement question is whether the evaluation captures summary-repair behavior rather than surface label agreement. RQ1--RQ2 use CSA validation probes as the primary oracle: accepted \ir{} sequences must produce the expected analyzer facts on the defect probe and visible regression probes, while hidden semantic variants exercise the same behavior through distinct code paths. Operator-label precision and recall are secondary diagnostics rather than pass/fail criteria. RQ3 further validates the source-level output by emitting each accepted \ir{} sequence as a CSA C++ patch candidate and checking task-specific analyzer behavior plus the full \code{check-clang-analysis} regression suite in isolated LLVM~22.x runs.

\paragraph*{Internal validity}
The key attribution question is whether the gains come from typed \ir{} semantics, rather than deterministic code generation or checked YAML syntax alone. RQ2 separates these factors: no-catalog keeps deterministic codegen but removes catalog semantics, while schema-only keeps legal names and fields but removes preconditions, effects, dependencies, and examples. Both variants trail full \ir{}, supporting the interpretation that the semantic layer of \ir{} is load-bearing. Consistent gains across three LLMs and the multi-defect stress test reduce model-specific and isolated-atom risk; shared denominators, protocols, and attempt budgets make the effect-size comparisons direct.

\paragraph*{External validity and reproducibility}
The scope is structured summary repair: summaries must be atomizable, repair decisions expressible as \ir{}, and repairs translatable and checkable with analyzer probes. Retargeting the workflow to another structured summary system, such as Infer procedure summaries or CodeQL data-flow models~\cite{calcagno2015infer,codeqlmodels}, would preserve this repair boundary but require system-specific atomizers, operator catalogs, and codegen backends.

Hosted-LLM nondeterminism may prevent bit-for-bit reproduction of raw outputs~\cite{sallou2024breaking}. However, the design constrains LLM outputs to a fixed \ir{}; deterministic parsing, codegen, and validation then determine the repair outcome. Nondeterminism therefore affects which \ir{} sequence the LLM proposes, not whether a proposed \ir{} sequence is well typed, how it is translated, or whether validation accepts it.

\section{Conclusion}
\label{sec:conclusion}

This paper presented \tool{}, to our knowledge the first counterexample-validated repair system for static-analyzer API summaries. \tool{} routes LLM-based repair through \ir{}: ordered operator statements over summary atoms with explicit bindings, parameters, applicability, effects, dependencies, and ordering. Deterministic code-generation backends translate accepted \ir{} sequences into C model functions and CSA patch candidates, and validation probes check the resulting analyzer behavior. On the CSA benchmark, \tool{} achieves at least 96\% pass@1 across three LLMs, substantially outperforming free-form and less constrained repair baselines, and remains effective on multi-defect stress tests. Accepted \ir{} sequences further generated CSA C++ patch candidates, each of which applied in an isolated per-task LLVM~22.x source-level validation run and passed the full CSA regression suite. These results show that using \ir{} to separate semantic repair selection from deterministic generation of validation code and CSA patches gives LLM-based summary repair a precise, reliable, and checkable target.

\IEEEtriggeratref{48}
\bibliographystyle{IEEEtran}
\bibliography{references}

\end{document}